\documentclass[journal,11pt,onecolumn,letterpaper]{IEEEtran}
\usepackage[margin=1in]{geometry}
\usepackage{amsmath,amssymb,mathtools,bm}
\usepackage{cite}
\usepackage{graphicx}
\usepackage{booktabs,array}
\usepackage{url}
\usepackage{algorithm}
\usepackage[noend]{algpseudocode}
\newtheorem{theorem}{\normalfont\bfseries Theorem}
\newtheorem{proposition}{\normalfont\bfseries Proposition}
\newtheorem{lemma}{\normalfont\bfseries Lemma}

\usepackage[colorlinks=true,linkcolor=red,citecolor=red,urlcolor=blue]{hyperref}
\hypersetup{pdftitle={Dual-Purpose Pilots for Blind Space-Time Nulling of Wideband Jammers in MIMO-OFDM},pdfauthor={M. A. Teeti},pdfsubject={Preprint},pdfkeywords={Jammer mitigation, MIMO-OFDM, cyclic prefix, secret subspace embedding, pilot design, polynomial matrices, blind subspace identification}}
\begin{document}
\emergencystretch=1em
\bstctlcite{IEEEexample:BSTcontrol}

\title{\LARGE Dual-Purpose Pilots for Blind Space-Time Nulling\\of Wideband Jammers in MIMO-OFDM}

\author{M.~A.~Teeti%
\thanks{This work received no funding. M.~A.~Teeti is an independent researcher, China (e-mail: teeti.moh@gmail.com).}}

\markboth{}{}

\IEEEspecialpapernotice{\normalfont\small This work has been submitted to the IEEE for possible publication. Copyright may be transferred\\without notice, after which this version may no longer be accessible.}

\maketitle

\begin{abstract}
Mitigation via subspace hiding (MASH) protects a multi-antenna base station from jammers by embedding user signals in a secret temporal subspace. Designed for flat fading, MASH applied per OFDM subcarrier is vulnerable to wideband jammers that need not use OFDM or obey the cyclic prefix (CP), potentially exhausting spatial degrees of freedom. It also incurs an overhead of at least one OFDM symbol per jammer antenna plus one per user. Here, the secret embedding is retained, but the jammer is nulled before CP removal via a short space-time convolutional filter. Dubbed convolutional MASH (C-MASH), the scheme requires only a few OFDM symbols of pilot overhead in total, as pilots both reveal the jammer and enable user channel estimation. Without channel knowledge, the pilots are canceled and the filter is blindly identified. It is proved that if the jammer is active at one sample position per OFDM symbol, one overhead symbol per jammer antenna is necessary and sufficient; at more positions, fewer can suffice. The CP must cover the user channels and filter, not the jammer channel. Simulations under strong CP-violating jamming show C-MASH outperforming even genie-aided per-subcarrier detection and approaching jammer-free performance with far more antennas than the jammer.
\end{abstract}

\section{Introduction}

\IEEEPARstart{A}{}{multi-antenna} base station (BS) may have excess spatial degrees of freedom for nulling a jammer. Exploiting them, however, requires first learning the jammer's spatial subspace, e.g., while users are silent or from unused pilot dimensions \cite{Do2018}. A frame-aware jammer can remain silent during this time, split its power between pilot and data phases \cite{Pirzadeh2016}, or change its beamformer over time \cite{MartiStuder2025TSP}. Mitigation via subspace hiding (MASH) \cite{MartiStuder2025TSP} removes this weakness by embedding user signals in a secret temporal subspace. This makes the jammer barrage-like, exposing its effective spatial subspace in the user-free orthogonal complement, which the jammer cannot avoid without knowing the embedding.

Applied per subcarrier, MASH has two limitations. First, an $N_J$-antenna jammer spans only $N_J$ spatial dimensions if it is CP-compliant, i.e., cyclic over the FFT window like synchronized OFDM with a long cyclic prefix (CP). Otherwise (CP-violating), an \emph{edge effect} (Fig.~\ref{fig:principle}(a)) spreads its $L_J$ channel taps over up to $\min\{B,N_JL_J\}$ of the $B$ dimensions \cite{MartiStuder2023}. Nulling all of them may leave too few for the users, but nulling only $N_J$ leaves residual jamming that grows with its power. Second, the $N_J$ empty and $U$ pilot dimensions (Fig.~\ref{fig:principle}(b)) cost $N_J+U$ of $L$ symbols, or up to $\min\{B,N_JL_J\}+U$ for CP-violating jammers, which is infeasible for short frames or small arrays.

This paper removes both limitations. The embedding is retained, but the jammer is nulled before the FFT by a convolutional filter, hence convolutional MASH (C-MASH). The edge effect thus no longer inflates the jammer's spatial dimension. No secret dimension is left empty, as all users share a few pilot dimensions. The embedding is common across subcarriers and thus survives the inverse FFT (IFFT), so the BS can access these dimensions before CP removal and cancel the pilots without channel knowledge. From the remaining jammer and noise, the BS blindly estimates a short space-time finite impulse response (FIR) filter that annihilates the jammer channel. The same pilots then yield the user channels.

\emph{Contributions:} (1)~A frame is introduced in which all $U$ users share $r$ pilot dimensions, even when $r<U$. (2)~Under mild conditions, $r=N_J$ is proved necessary and sufficient to identify the annihilating filter if the jammer is active at only one sample position per OFDM symbol; at more positions, fewer pilot dimensions can suffice. For $r\ge2$, a jammer that knows the pilots but not the secret embedding cannot hide completely by copying them. Jammers occupying fewer than $r$ dimensions over time, such as tones and bursts, can also be canceled, although their channels cannot be fully identified. (3)~The minimum filter order is derived from results on minimal polynomial bases and is $\lceil N_J(L_J-1)/(B-N_J)\rceil$ for generic channels. The CP need only cover the user channels and the filter, not the jammer channel. A blind receiver is developed that also estimates the filter order. Under strong CP-violating jamming, its spectral efficiency (SE) exceeds that of MASH, the space-time equalizer of \cite{TangHeath2005} with the same training overhead, and even genie-aided per-subcarrier detection.

\emph{Related work:} Classical anti-jamming techniques such as frequency hopping and direct-sequence spreading lose their protection when a high-power jammer covers the whole band, which makes multi-antenna receivers a promising defense \cite{PirayeshZeng2022}. Marti \emph{et al.} \cite{MartiKolleStuder2022} estimate the subspace of a single-antenna jammer jointly with the channel and data. Like MASH, this method and ours with unused pilot dimensions \cite{Teeti2026} assume flat fading, and the extension of MASH to frequency-selective channels is left to future work in \cite{MartiStuder2025TSP}. Within OFDM, secret phase shifts of the subcarriers \cite{Liang2020} prevent a disguised jammer from imitating the legitimate signal but do not suppress it. Spreading each group of symbols over several subcarriers \cite{Yun2026} recovers the data if enough remain unjammed, but only for a single-antenna point-to-point link with known channel.

Against conventional interference, empty dimensions are not needed, because known training symbols reveal both the channel and the interference statistics \cite{LiSollenberger1999,Jeremic2004}. Pilots at random positions also reveal a reactive single-antenna jammer if the sender channel is known from a preamble that arrives before the jamming starts \cite{Yan2016}. Could pilots in secret dimensions then replace the empty dimensions in MASH? For a single user, a single-antenna attacker, and a frequency-flat channel, a secret random pilot lets the BS estimate the attacker subspace \cite{MartiStuder2024}. For multiple users and a multi-antenna jammer that chooses when to transmit and may even replicate the pilots, we know of no comparable result, and Section~\ref{sec:cmash} derives one.

Space-time filters over antennas and delays have long been used against wideband jammers in GPS receive arrays \cite{FanteVaccaro2000}. This works because GPS signals lie far below the noise. In the uplink, the filters would also suppress the users. Applied before the FFT, they also avoid the edge term of an interferer whose CP is not aligned with that of the desired signal \cite{ThomasVook2003}. Closest to our receiver are the space-time equalizers for such interference from neighboring base stations \cite{Breinholt2002}, other users, or jammers \cite{TangHeath2005,TangHeath2008}. Without a secret embedding, they rely on known channels \cite{Breinholt2002,TangHeath2008}, training symbols \cite{ThomasVook2003,TangHeath2005,TangHeath2008}, or the CP redundancy \cite{ThomasVook2003}. A smart jammer can defeat all of them: it hides its channel, stays silent during training or corrupts it, and aligns its CP with the users' CP \cite{ThomasVook2003}.

Blind subspace methods need no training, since for a channel with more outputs than inputs, the noise subspace of the output covariance is spanned by filters that annihilate the channel and identify it blindly \cite{Moulines1995,AbedMeraim1997}. Minimal polynomial bases describe all such filters \cite{Forney1975,ZunigaHenrion2009,VanDoorenDopico2018}. In a jammed uplink, however, they would annihilate the users and the jammer alike, because both are present in every sample. These methods also require a full-rank input covariance \cite{Moulines1995}, i.e., a persistently exciting input \cite{Willems2005}, which a jammer has no reason to provide.

\section{System Model}\label{sec:model}
Consider the uplink of a CP-OFDM system in which a BS with $B$ antennas serves $U$ single-antenna users in the presence of an $N_J$-antenna jammer, with $U+N_J<B$. Each frame contains $L$ OFDM symbols of $N$ subcarriers with a CP of $N_{\rm cp}<N$ samples, i.e., $T_0=N+N_{\rm cp}$ samples per symbol. The positions $q=0,\dots,N_{\rm cp}-1$ within a symbol carry the CP, and $q=N_{\rm cp},\dots,T_0-1$ form the FFT window.

\subsection{Secret Embedding With Shared Pilot Dimensions}\label{sec:frame}
\begin{figure}[!t]
	\centering
	\includegraphics[width=0.75\columnwidth]{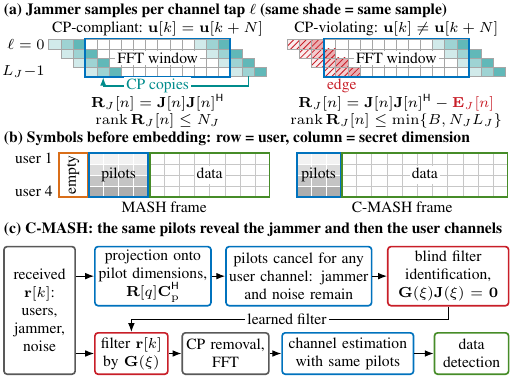}
	\caption{(a) Edge effect. (b) Symbols on one subcarrier before the multiplication by $\mathbf C$; the shades mark the different pilots of the users. (c) \mbox{C-MASH} receiver.}
	\label{fig:principle}
\end{figure}

As in MASH \cite{MartiStuder2025TSP}, the users hide their signals over time with a secret matrix. Let $\mathbf C\in\mathbb C^{L\times L}$ be a Haar-distributed unitary matrix that only the BS and the users know and that is redrawn for every frame. We partition it as $\mathbf C=[\mathbf C_{\rm p}^{\mathsf T},\mathbf C_{\rm d}^{\mathsf T}]^{\mathsf T}$ with $\mathbf C_{\rm p}\in\mathbb C^{r\times L}$ and $\mathbf C_{\rm d}\in\mathbb C^{(L-r)\times L}$, and call each row of $\mathbf C$ a secret dimension. It spreads a pilot or data symbol over all $L$ OFDM symbols and costs as much as one. The $r$ rows $\mathbf c_1^{\mathsf T},\dots,\mathbf c_r^{\mathsf T}$ of $\mathbf C_{\rm p}$ are the \emph{pilot dimensions}, and those of $\mathbf C_{\rm d}$ the data dimensions. On subcarrier $n$, users transmit
\begin{equation}\label{eq:embed}
	\mathbf S[n]=\mathbf P[n]\mathbf C_{\rm p}+\mathbf S_{\rm d}[n]\mathbf C_{\rm d}\in\mathbb C^{U\times L},
\end{equation}
where $\mathbf P[n]\in\mathbb C^{U\times r}$ and $\mathbf S_{\rm d}[n]\in\mathbb C^{U\times(L-r)}$ hold the unit-power pilot and data symbols, see Fig.~\ref{fig:principle}(b).

The users share the pilot dimensions, but not a pilot sequence. To separate the users, we use the idea of \cite{Barhumi2003} that cyclic delays of one base sequence separate the transmit antennas in an OFDM symbol. 5G New Radio also does so for its sounding reference signal with predefined base sequences \cite{3gpp38211}. The pilot of user $u$ in dimension $i$ is entry $(u,i)$ of $\mathbf P[n]$,
\begin{equation}\label{eq:pilots}
	p_{u,i}[n]=a_i[n]e^{-j2\pi n(u-1)\Delta/N},\quad n=0,\dots,N-1,
	 \end{equation}
where $\Delta=\lfloor N/U\rfloor$, and the base sequence $a_i[n]$, common to all users, has $|a_i[n]|=1$ and i.i.d. uniform phases from the shared secret, independent of $\mathbf C$. Thus, $r$ is the pilot overhead in OFDM symbols, while there are $rU$ pilot sequences. For $r<U$, the users cannot be separated on a single subcarrier. Instead, the phase ramp in \eqref{eq:pilots} delays the pilots of user $u$ cyclically by $(u-1)\Delta$ samples. This separates the users in delay if their channels after the receive filter have at most $\Delta$ taps, a mild condition, since these taps must also fit into the CP (Section~\ref{sec:cpc}).

The samples at position $q$ of the $L$ symbols with CP are $\mathbf X[q]=\operatorname{IFFT}\{\mathbf S[n]\}\in\mathbb C^{U\times L}$, where the IFFT over the subcarriers $n$ uses the factors $W_{n,q}=e^{j2\pi n(q-N_{\rm cp})/N}/\sqrt N$. Since $\mathbf C_{\rm p}$ and $\mathbf C_{\rm d}$ are the same on all subcarriers, \eqref{eq:embed} gives
\begin{equation}\label{eq:timeembed}
	\mathbf X[q]=\bigg(\sum_{n=0}^{N-1}\mathbf P[n]W_{n,q}\bigg)\mathbf C_{\rm p}+\bigg(\sum_{n=0}^{N-1}\mathbf S_{\rm d}[n]W_{n,q}\bigg)\mathbf C_{\rm d}.
\end{equation}
The pilots and the data thus keep their secret dimensions in the time domain. As $\mathbf C$ is unitary, $\mathbf C_{\rm p}\mathbf C_{\rm p}^{\mathsf H}=\mathbf I$ and $\mathbf C_{\rm d}\mathbf C_{\rm p}^{\mathsf H}=\mathbf 0$. The projection onto the pilot dimensions, ${\mathbf X_{\rm p}[q]\triangleq\mathbf X[q]\mathbf C_{\rm p}^{\mathsf H}=\sum_{n=0}^{N-1}\mathbf P[n]W_{n,q}}$, therefore leaves only the pilots at every position $q$, before CP removal.

Entry $(u,i)$ of $\mathbf X_{\rm p}[q]\in\mathbb C^{U\times r}$ is the pilot sample of user $u$ in pilot dimension $i$. The phase ramp in \eqref{eq:pilots} changes the factor $W_{n,q}$ into $W_{n,q-(u-1)\Delta}$, so
\begin{equation}\label{eq:phi}
	[\mathbf X_{\rm p}[q]]_{u,i}=\sum_{n=0}^{N-1}a_i[n]W_{n,q-(u-1)\Delta}=\varphi_i[q-(u-1)\Delta],
\end{equation}
where $\varphi_i[q]=\operatorname{IFFT}\{a_i[n]\}$ is the base sequence in the time domain and has period $N$. In each pilot dimension, all users thus send the same waveform, but user $u$ sends it with a delay of $(u-1)\Delta$ samples. The pilots occupy all subcarriers, since a CP-compliant jammer could otherwise hide on those that carry data in these dimensions.

\subsection{Channels and Received Signal}
With frequency-selective user and jammer channels of $L_u$ and $L_J$ taps, the received signal is
\begin{equation}\label{eq:rx}
	\mathbf r[k]=
	\sum_{\ell=0}^{L_u-1}\mathbf H_\ell\mathbf x[k-\ell]
	+\sum_{\ell=0}^{L_J-1}\mathbf J_\ell\mathbf u[k-\ell]
	+\mathbf w[k],
\end{equation}
where $\mathbf x[k]\in\mathbb C^U$ and $\mathbf u[k]\in\mathbb C^{N_J}$ are the user and jammer samples, $\mathbf H_\ell\in\mathbb C^{B\times U}$ and $\mathbf J_\ell\in\mathbb C^{B\times N_J}$ are the channel taps, and $\mathbf w[k]\sim\mathcal{CN}(\mathbf 0,\sigma^2\mathbf I_B)$ is the noise. The frame starts at $k_0$, and sample $q$ of symbol $s$ is at $k=k_0+sT_0+q$.

The users are synchronized to the BS, with residual timing offsets included in the $L_u\le N_{\rm cp}+1$ taps, and their carrier frequency offsets are compensated. The BS knows $L_u$ or an upper bound on it, which then replaces $L_u$. For the jammer, we assume neither an OFDM waveform nor a CP, synchronization, or a relation between $L_J$ and $N_{\rm cp}$. Its equivalent sampled channel, which absorbs its timing offset, only has to be FIR and, like the user channels, constant over the frame duration $T_{\rm frame}$. This requires $f_{\rm D}T_{\rm frame}\ll1$ for the maximum Doppler shift $f_{\rm D}$, especially for a strong jammer. The jammer knows the frame structure but not $\mathbf C$, and gains nothing on average by relaying the user signals, which contain $\mathbf C$ (Section~\ref{sec:num}).

\section{Observing the Jammer Through the Pilots}\label{sec:cmash}
C-MASH trains an FIR filter in the pilot dimensions and applies it before CP removal, see Fig.~\ref{fig:principle}(c). This section derives the user-free observations and shows when they suffice.

\subsection{Projection Onto the Pilot Dimensions}\label{sec:obs}
Let $\mathbf R[q]\in\mathbb C^{B\times L}$, $\mathbf U[q]\in\mathbb C^{N_J\times L}$, and $\mathbf W[q]\in\mathbb C^{B\times L}$ collect $\mathbf r[k]$, $\mathbf u[k]$, and $\mathbf w[k]$ at $k=k_0+sT_0+q$, $s=0,\dots,L-1$, i.e., at position $q$ of the $L$ symbols, where $q<0$ refers to samples before the symbol. The user channels spread each symbol into the first $L_u-1$ samples of the next one. For the other positions, $q=L_u-1,\dots,T_0-1$, \eqref{eq:rx} gives
\begin{equation}\label{eq:Rq}
	\mathbf R[q]=\sum_{\ell=0}^{L_u-1}\mathbf H_\ell\mathbf X[q-\ell]+\sum_{\ell=0}^{L_J-1}\mathbf J_\ell\mathbf U[q-\ell]+\mathbf W[q],
\end{equation}
where $\mathbf X[q-\ell]$ contains the pilots and the data of the users, see \eqref{eq:timeembed}. The projection onto the pilot dimensions yields $\mathbf R[q]\mathbf C_{\rm p}^{\mathsf H}$ with the columns $\mathbf z_1[q],\dots,\mathbf z_r[q]\in\mathbb C^B$. It removes the data, since $\mathbf C_{\rm d}\mathbf C_{\rm p}^{\mathsf H}=\mathbf 0$, and combines samples over the symbols but not over $q$, so the convolutions of \eqref{eq:rx} remain. Column $i$ is
\begin{equation}\label{eq:zi}
	\mathbf z_i[q]=
	\sum_{\ell=0}^{L_u-1}\mathbf H_\ell\mathbf x_{{\rm p},i}[q-\ell]
	+\sum_{\ell=0}^{L_J-1}\mathbf J_\ell\tilde{\mathbf u}_i[q-\ell]
	+\tilde{\mathbf w}_i[q],
\end{equation}
where $\mathbf x_{{\rm p},i}[q]\in\mathbb C^U$ is column $i$ of $\mathbf X_{\rm p}[q]$, $\tilde{\mathbf u}_i[q]=\mathbf U[q]\mathbf c_i^*$ is a virtual jammer input, and the noise $\tilde{\mathbf w}_i[q]=\mathbf W[q]\mathbf c_i^*\sim\mathcal{CN}(\mathbf 0,\sigma^2\mathbf I_B)$ is white in $i$ and $q$, since $\mathbf C_{\rm p}\mathbf C_{\rm p}^{\mathsf H}=\mathbf I$.

Each virtual input combines the jammer samples of all $L$ symbols with secret weights, so the jammer can neither avoid the pilot dimensions by muting symbols nor stay silent during training. Since the rows of $\mathbf C_{\rm p}$ span a random subspace, every matrix $\mathbf X$ with $L$ columns that is independent of $\mathbf C$ satisfies $\operatorname{rank}(\mathbf X\mathbf C_{\rm p}^{\mathsf H})=\min\{\operatorname{rank}\mathbf X,r\}$ with probability one.

\subsection{Annihilating Filters}\label{sec:annih}
With the unit-delay operator $\xi$, $\xi^\ell\mathbf x[k]=\mathbf x[k-\ell]$, filtering becomes a multiplication of polynomials. The channels are the polynomial matrices $\mathbf H(\xi)=\sum_{\ell=0}^{L_u-1}\mathbf H_\ell\xi^\ell$ and $\mathbf J(\xi)=\sum_{\ell=0}^{L_J-1}\mathbf J_\ell\xi^\ell$. C-MASH seeks an FIR filter $\mathbf G(\xi)=\sum_{m=0}^{p}\mathbf G_m\xi^m$ of order $p$ that annihilates the jammer channel, i.e., $\mathbf G(\xi)\mathbf J(\xi)=\mathbf 0$. Applied to the received signal, the filter gives $\mathbf y_{\rm f}[k]=\mathbf G(\xi)\mathbf r[k]=\sum_{m=0}^p\mathbf G_m\mathbf r[k-m]$, i.e.,
\begin{equation}\label{eq:yf}
	\mathbf y_{\rm f}[k]=\mathbf G(\xi)\mathbf H(\xi)\mathbf x[k]+\mathbf G(\xi)\mathbf J(\xi)\mathbf u[k]+\mathbf G(\xi)\mathbf w[k],
\end{equation}
so the jammer vanishes for every sequence $\mathbf u[k]$, regardless of its waveform, statistics, or activity. The rows of the filter lie in the polynomial left null space of $\mathbf J(\xi)$, whose rank is $B-\rho$, where $\rho=\max_{\xi_0\in\mathbb C}\operatorname{rank}\mathbf J(\xi_0)$ is the normal rank of the jammer channel. A generic channel (taps with a joint density, e.g., i.i.d. Rayleigh fading) has $\rho=N_J$ and hence $B-N_J$ independent annihilators, see Section~\ref{sec:order}.

For one row $\mathbf g^{\mathsf T}(\xi)=\sum_{m=0}^p\mathbf g_m^{\mathsf T}\xi^m$ of $\mathbf G(\xi)$, the coefficient of $\xi^t$ in $\mathbf g^{\mathsf T}(\xi)\mathbf J(\xi)$ is $\sum_m\mathbf g_m^{\mathsf T}\mathbf J_{t-m}$, with $\mathbf J_\ell=\mathbf 0$ for $\ell\notin\{0,\dots,L_J-1\}$. Let $P=p+L_J$, $\underline{\mathbf g}^{\mathsf T}=[\mathbf g_0^{\mathsf T},\dots,\mathbf g_p^{\mathsf T}]$, and let $\mathcal T_p(\mathbf J)\in\mathbb C^{B(p+1)\times N_JP}$ (and likewise $\mathcal T_p(\mathbf H)$) be block-Toeplitz with the blocks $\mathbf J_{t-m}$, $m=0,\dots,p$, $t=0,\dots,P-1$. Then
\begin{equation}\label{eq:polycoef}
	\mathbf g^{\mathsf T}(\xi)\mathbf J(\xi)=\mathbf 0
	\quad\Longleftrightarrow\quad
	\underline{\mathbf g}^{\mathsf T}\mathcal T_p(\mathbf J)=\mathbf 0,
\end{equation}
i.e., these annihilators form the left null space $\operatorname{lnull}(\mathcal T_p(\mathbf J))$.

\subsection{Cancellation of the Pilots}\label{sec:cancel}
The observations $\mathbf z_i[q]$ in \eqref{eq:zi} still contain the pilots, which the BS cannot subtract without knowing the user channels. We thus cancel them in three steps for every user channel.

\emph{Step 1 (Windows):} A filter of order $p$ combines $p+1$ consecutive samples, so we stack as many observations in a window $\bar{\mathbf z}_i[q]$. By \eqref{eq:zi}, this window depends on $L_u+p$ consecutive pilot vectors and on $P=p+L_J$ consecutive virtual inputs. We stack them in the same way,
\begin{equation}\label{eq:stackdef}
	\begin{aligned}
		\bar{\mathbf z}_i[q]&=\big[\mathbf z_i^{\mathsf T}[q],\dots,\mathbf z_i^{\mathsf T}[q-p]\big]^{\mathsf T}\in\mathbb C^{B(p+1)},\\
		\bar{\boldsymbol\varphi}_i[q]&=\big[\mathbf x_{{\rm p},i}^{\mathsf T}[q],\dots,\mathbf x_{{\rm p},i}^{\mathsf T}[q-L_u-p+1]\big]^{\mathsf T}\in\mathbb C^{D},\\
		\bar{\mathbf u}_i[q]&=\big[\tilde{\mathbf u}_i^{\mathsf T}[q],\dots,\tilde{\mathbf u}_i^{\mathsf T}[q-P+1]\big]^{\mathsf T}\in\mathbb C^{N_JP},
	\end{aligned}
\end{equation}
with $D=U(L_u+p)$, and call $\bar{\boldsymbol\varphi}_i[q]$ a pilot window. Equation~\eqref{eq:zi} holds for each of the $p+1$ samples $\mathbf z_i[q],\dots,\mathbf z_i[q-p]$ of the window. Written below one another, these $p+1$ equations form a single matrix equation,
\begin{equation}\label{eq:window}
	\bar{\mathbf z}_i[q]=\mathcal T_p(\mathbf H)\bar{\boldsymbol\varphi}_i[q]+\mathcal T_p(\mathbf J)\bar{\mathbf u}_i[q]+\bar{\mathbf w}_i[q],
\end{equation}
where $\bar{\mathbf w}_i[q]$ stacks the noise. Since \eqref{eq:zi} must hold for all $p+1$ samples, there are $M_q=T_0-L_u-p+1$ windows in each pilot dimension, $q\in\mathcal Q_p=\{L_u-1+p,\dots,T_0-1\}$.

\emph{Step 2 (Collection of all windows):} The channel matrices in \eqref{eq:window} are the same for all positions $q$ and all pilot dimensions $i$. Placing all $rM_q$ windows side by side therefore gives
\begin{equation}\label{eq:stack}
	\mathcal Z_p=\mathcal T_p(\mathbf H)\boldsymbol\Phi_p+\mathcal T_p(\mathbf J)\mathcal U_p+\mathcal W_p,
\end{equation}
where $\mathcal Z_p,\mathcal W_p\in\mathbb C^{B(p+1)\times rM_q}$, $\boldsymbol\Phi_p\in\mathbb C^{D\times rM_q}$, and $\mathcal U_p\in\mathbb C^{N_JP\times rM_q}$ have the columns $\bar{\mathbf z}_i[q]$, $\bar{\mathbf w}_i[q]$, $\bar{\boldsymbol\varphi}_i[q]$, and $\bar{\mathbf u}_i[q]$.

\emph{Step 3 (Cancellation):} In \eqref{eq:stack}, the user channels are unknown, but the pilot matrix $\boldsymbol\Phi_p$ is known to the BS. Let the columns of $\mathbf V_p\in\mathbb C^{rM_q\times K_p}$ be an orthonormal basis of the null space of $\boldsymbol\Phi_p$, i.e., $\boldsymbol\Phi_p\mathbf V_p=\mathbf 0$, where $K_p$ is the dimension of this space. Multiplying \eqref{eq:stack} by $\mathbf V_p$ from the right thus cancels the pilots for every user channel and gives
\begin{equation}\label{eq:hankel}
	\begin{aligned}
		\mathcal H_p&=\mathcal Z_p\mathbf V_p=\mathcal T_p(\mathbf J)\mathbf A_p+\widetilde{\mathcal W}_p,\\
		\mathbf A_p&=\mathcal U_p\mathbf V_p\in\mathbb C^{N_JP\times K_p},\qquad\widetilde{\mathcal W}_p=\mathcal W_p\mathbf V_p.
	\end{aligned}
\end{equation}
The $K_p$ columns of $\mathcal H_p$ are the user-free observations. Known inputs are removed likewise in subspace system identification \cite{VerhaegenDewilde1992}, and pilots with unknown channels in full-duplex radios \cite{AzimiEriksson2026}. The following lemma gives $K_p$ and shows that the pilot windows are linearly independent whenever possible.
\begin{lemma}\label{lem:pilot}
	Let $N_{\rm cp}\ge L_u+p-1$ and $L_u+p\le\Delta$, with $D=U(L_u+p)$ as above.
	\begin{enumerate}
		\item[(a)] For any nonzero pilot symbols $a_i[n]$, the windows $\bar{\boldsymbol\varphi}_i[q]$, $q\in\mathcal Q_p$, of a single pilot dimension $i$ span $\mathbb C^D$. Hence, $\operatorname{rank}\boldsymbol\Phi_p=D$, and the number of user-free observations is
		\begin{equation}\label{eq:Kp}
			K_p=rM_q-D.
		\end{equation}
		\item[(b)] With probability one, any $D$ windows $\bar{\boldsymbol\varphi}_i[q]$ that differ in $i$ or in $q$ modulo $N$ are linearly independent.
	\end{enumerate}
\end{lemma}
\begin{IEEEproof}
	See the Appendix.
\end{IEEEproof}

The cancellation costs $D$ observations only once, since the user channels are the same. Every further pilot dimension adds $M_q$ observations, as many as an empty one. The lemma also holds with guard bands, where the pilots are zero, if at least $D$ consecutive subcarriers carry pilots, which only limits $p$. The noise $\widetilde{\mathcal W}_p$ in \eqref{eq:hankel} stays practically white, since $\mathbf V_p^{\mathsf H}\mathbf V_p=\mathbf I$.

\subsection{Blind Identifiability}\label{sec:ident}
If the annihilators are identifiable, the filter cancels every signal that the jammer can send, even one never observed. A jammer that excites only a part of its channel reveals only this part, which can suffice for the same frame (Section~\ref{sec:reuse}).

Without noise, every annihilator satisfies $\underline{\mathbf g}^{\mathsf T}\mathcal H_p=\mathbf 0$. The annihilators are identifiable if the converse holds as well, i.e., if $\mathcal H_p$ and $\mathcal T_p(\mathbf J)$ have the same left null space, or equivalently,
\begin{equation}\label{eq:identcond}
	\operatorname{rank}(\mathcal{T}_p(\mathbf{J})\mathbf{A}_p)=\operatorname{rank}\mathcal{T}_p(\mathbf{J}).
\end{equation}
A sufficient condition is that $\mathbf{A}_p$ has full row rank $N_JP$, as in \cite{Moulines1995}, known as persistent excitation \cite{Willems2005}. Here, however, the jammer decides when and from which antennas it transmits.

To see when $\mathbf A_p$ has full row rank, let $\mathbf a^{\mathsf T}=[\mathbf a_0^{\mathsf T},\dots,\mathbf a_{P-1}^{\mathsf T}]$ with $\mathbf a_t\in\mathbb C^{N_J}$ combine the $N_JP$ jammer samples of a window. By the definition of $\mathbf V_p$, $\mathbf a^{\mathsf T}\mathbf A_p=\mathbf a^{\mathsf T}\mathcal U_p\mathbf V_p=\mathbf 0$ holds if and only if $\mathbf a^{\mathsf T}\mathcal U_p$ is a combination of the rows of $\boldsymbol\Phi_p$, i.e., if there is a vector $\mathbf m\in\mathbb C^D$ with
\begin{equation}\label{eq:escape}
	\sum_{t=0}^{P-1}\mathbf a_t^{\mathsf T}\mathbf U[q-t]\mathbf c_i^*=\mathbf m^{\mathsf T}\bar{\boldsymbol\varphi}_i[q]\quad\forall i,~\forall q\in\mathcal Q_p.
\end{equation}
In words, a combination of the jammer samples escapes the observations if and only if it looks like the pilots, with the same weights $\mathbf m$ in all windows and pilot dimensions. Thus, $\mathbf A_p$ has full row rank unless this happens for some $\mathbf a\ne\mathbf 0$.

We now ask how many pilot dimensions are needed for the full row rank of $\mathbf A_p$. Consider a jammer that is active only at a single position $q'$ of the OFDM symbols. This position lies in the $P$ windows $q=q',\dots,q'+P-1$, and we call it interior if all of them are available, i.e., if $q'\in\{L_u-1+p,\dots,T_0-P\}$. The BS then observes the jammer only through the $N_J\times r$ matrix $\mathbf U[q']\mathbf C_{\rm p}^{\mathsf H}$. To distinguish the $N_J$ antennas, its rows must be linearly independent, which requires $r\ge N_J$. By the following theorem, $r=N_J$ suffices.
\begin{theorem}\label{thm:ident}
	Let the conditions of Lemma~\ref{lem:pilot} hold, and let $r(N-P)\ge D$. Let the jammer be active only at one interior position $q'$, with $\operatorname{rank}\mathbf U[q']=N_J$, and let its samples not depend on $\mathbf C$.
	\begin{enumerate}
		\item[(a)] If $r\ge N_J$, then $\operatorname{rank}\mathbf A_p=N_JP$ with probability one.
		\item[(b)] If $r<N_J$, then $\operatorname{rank}\mathbf A_p\le rP<N_JP$ for every $\mathbf C$ and all pilot symbols.
		\item[(c)] If the jammer is also active at other positions, (a) remains true except for a set of additional samples of measure zero.
	\end{enumerate}
\end{theorem}
\begin{IEEEproof}
	(a) Let \eqref{eq:escape} hold for some $\mathbf a$ and $\mathbf m$. We show that $\mathbf m=\mathbf 0$ and then $\mathbf a=\mathbf 0$. In each pilot dimension, only the $P$ windows $q=q'+t$, $t=0,\dots,P-1$, contain the active position. All other windows give $\mathbf m^{\mathsf T}\bar{\boldsymbol\varphi}_i[q]=0$. In each dimension, they cover at least $N-P$ positions modulo $N$, so they include $r(N-P)\ge D$ windows that differ in $i$ or in $q$ modulo $N$. By Lemma~\ref{lem:pilot}(b), $D$ of them are linearly independent, so $\mathbf m=\mathbf 0$. The left-hand side of \eqref{eq:escape} is thus zero for all windows. The window $q=q'+t$ contains the active position at lag $t$ only, which gives $\mathbf a_t^{\mathsf T}\mathbf U[q']\mathbf C_{\rm p}^{\mathsf H}=\mathbf 0$. Since $\operatorname{rank}\mathbf U[q']=N_J\le r$, the matrix $\mathbf U[q']\mathbf C_{\rm p}^{\mathsf H}$ has full row rank with probability one (Section~\ref{sec:obs}), so $\mathbf a_t=\mathbf 0$ for every $t$.

	(b) Only $P$ windows per pilot dimension contain the active position, so $\operatorname{rank}\mathbf A_p\le\operatorname{rank}\mathcal U_p\le rP$.

	(c) For given $\mathbf C$ and pilots that satisfy (a), $\mathbf A_p=\mathcal U_p\mathbf V_p$ is linear in the jammer samples, so the determinants of its $N_JP\times N_JP$ submatrices are polynomials in them. By (a), one of these determinants is nonzero if the additional samples are zero. This polynomial is thus not identically zero and vanishes only for a set of additional samples of measure zero.
\end{IEEEproof}

The condition $r(N-P)\ge D$ provides enough windows without the jammer and is mild for $N\gg P$. For this jammer, fewer than $N_J$ dimensions do not suffice, not even if they are empty ($a_i[n]=0$). For a generic channel and the orders of interest, $\mathcal T_p(\mathbf J)$ has full column rank (Section~\ref{sec:order}), and the rank deficit in (b) violates \eqref{eq:identcond}. The proposed frame thus reserves the smallest number of dimensions for this jammer, $N_J$ instead of $N_J+U$.

If the jammer is active at $\kappa$ interior positions at least $P$ apart, every pilot dimension observes it $\kappa$ times. With $\kappa P$ in place of $P$, the proof of (a) requires only that the $r\kappa$ observed vectors together span $\mathbb C^{N_J}$, so $r<N_J$ can suffice.

Some signals prevent identification for every $r$ but are still canceled (Section~\ref{sec:reuse}). A burst of $b<P$ samples within one OFDM symbol gives $\operatorname{rank}\mathbf{A}_p\le b+P-1<N_JP$ for $N_J\ge2$, and one tone per antenna gives $\operatorname{rank}\mathbf A_p\le N_J$.

\subsection{Jammers That Know the Pilots}\label{sec:copy}
A jammer that knows the pilots may try to satisfy \eqref{eq:escape} by imitating them. The empty dimensions of MASH reveal it \cite{MartiStuder2025TSP}, but here, all observations contain pilots. We call a jammer invisible if $\mathbf A_p=\mathbf 0$, i.e., if \eqref{eq:escape} is solvable for all $\mathbf a$. By the following proposition, this is possible only for $r=1$.
\begin{proposition}\label{prop:copy}
	Let the conditions of Lemma~\ref{lem:pilot} hold, and let the jammer samples depend on the pilots but not on $\mathbf C$.
	\begin{enumerate}
		\item[(a)] For $r=1$ and $L_J\le L_u$, every signal of the form $\mathbf u[k_0+sT_0+q]=\sum_{u=1}^U\mathbf b_{s,u}\varphi_1[q-(u-1)\Delta]$, $q=0,\dots,T_0-1$, with arbitrary vectors $\mathbf b_{s,u}\in\mathbb C^{N_J}$ is invisible.
		\item[(b)] For $r\ge2$, every jammer signal that is active at some position $q\in\mathcal Q_p$ is visible with probability one.
	\end{enumerate}
\end{proposition}
\begin{IEEEproof}
	See the Appendix.
\end{IEEEproof}

With a single pilot dimension, the jammer can thus hide behind the users. With two, it would need the same weights in both, which depend on $\mathbf C$. With Theorem~\ref{thm:ident}, this gives the rule $r\ge\max\{N_J,2\}$, although visibility does not imply \eqref{eq:identcond}.

\subsection{Cancellation in the Same Frame}\label{sec:reuse}
The filter is applied to the frame from which it is estimated, so it needs to cancel only the jamming of this frame. We say that the jammer occupies $\delta$ dimensions over time if the rows of all matrices $\mathbf U[q]$ in the windows, $q=L_u-L_J,\dots,T_0-1$, span a subspace $\mathcal X\subseteq\mathbb C^{1\times L}$ of dimension $\delta$. The following proposition shows that $\delta<r$ suffices.
\begin{proposition}\label{prop:sameframe}
	Let the conditions of Lemma~\ref{lem:pilot} hold, and let the jammer samples depend neither on $\mathbf C$ nor on the pilots. If the jammer occupies fewer than $r$ dimensions over time, i.e., $\delta<r$, then, with probability one, every filter $\underline{\mathbf G}=[\mathbf G_0,\dots,\mathbf G_p]$ with $\underline{\mathbf G}\mathcal{H}_p=\mathbf 0$ in the noiseless case removes the jammer from all FFT windows of the frame.
\end{proposition}
\begin{IEEEproof}
	See the Appendix.
\end{IEEEproof}

The reason is that, for $\delta<r$, there are weights $\beta_i$, not all zero, with $\sum_i\beta_i\bar{\mathbf u}_i[q]=\mathbf 0$ for all $q$. The combination $\sum_i\beta_i\bar{\mathbf z}_i[q]$ of the windows \eqref{eq:window} is thus free of the jammer and determines the user part. Once this part is known, the other combinations act like empty dimensions. For example, a tone changes only by a phase factor from symbol to symbol, so one tone per antenna occupies at most $N_J$ dimensions, and $r=N_J+1$ suffices. A jammer active only at interior positions of $s<N_J$ symbols, to which Theorem~\ref{thm:ident} does not apply, occupies at most $s$ dimensions, so $r=s+1$ suffices, e.g., $r=2$ for a burst in one symbol.

\section{Edge Effect, Filter Order, and CP Condition}\label{sec:edge}
This section explains the edge effect, derives the minimal filter order, and shows how the filter acts on users and noise.

\subsection{Edge Effect of a CP-Violating Jammer}
Consider the jammer part $\sum_\ell\mathbf J_\ell\mathbf u[k-\ell]$ of \eqref{eq:rx} in one OFDM symbol after CP removal, with the remaining samples numbered $k=0,\dots,N-1$. Tap $\ell$ delivers the $N$ jammer samples $\mathbf u[-\ell],\dots,\mathbf u[N-1-\ell]$, of which the first $\ell$ were sent before the window (Fig.~\ref{fig:principle}(a)). The FFT turns the delay into a phase factor, so the jammer part on subcarrier $n$ is
\begin{equation}\label{eq:edgecov}
	\sum_{\ell}\mathbf J_\ell e^{-j\frac{2\pi n\ell}{N}}\widehat{\mathbf u}_\ell[n],\quad
	\widehat{\mathbf u}_\ell[n]=\frac{1}{\sqrt N}\!\sum_{k=-\ell}^{N-1-\ell}\!\mathbf u[k]e^{-j\frac{2\pi nk}{N}}.
\end{equation}

With a CP, the samples before the window repeat those at its end, i.e., $\mathbf u[k]=\mathbf u[k+N]$ for $k<0$. All taps then deliver the same $N$ samples, all $\widehat{\mathbf u}_\ell[n]$ are equal, and the sum in \eqref{eq:edgecov} is $\mathbf J[n]\widehat{\mathbf u}_0[n]$ with the frequency response $\mathbf J[n]=\mathbf J(e^{-j2\pi n/N})$ of the jammer channel. It lies in the $N_J$-dimensional column space of $\mathbf J[n]$, whose removal eliminates the jammer. Without a CP, taps $\ell$ and $\ell'$ have only $N-|\ell-\ell'|$ samples in common, so the vectors $\widehat{\mathbf u}_\ell[n]$ differ and the sum leaves this space.

To quantify this edge effect, let the jammer be white with $\mathbb E\{\mathbf u[k]\mathbf u[k]^{\mathsf H}\}=\mathbf I$, and let $L_J\le N$. Only common samples are correlated, so $\mathbb E\{\widehat{\mathbf u}_\ell[n]\widehat{\mathbf u}_{\ell'}[n]^{\mathsf H}\}=(1-|\ell-\ell'|/N)\mathbf I$. The covariance of the sum in \eqref{eq:edgecov} is therefore
\begin{equation}\label{eq:RJ}
	\begin{aligned}
		\mathbf R_J[n]&=\sum_{\ell,\ell'}\Big(1-\frac{|\ell-\ell'|}{N}\Big)\mathbf{J}_\ell\mathbf{J}_{\ell'}^{\mathsf{H}} e^{-j\frac{2\pi n(\ell-\ell')}{N}}\\
		&=\mathbf{J}[n]\mathbf{J}[n]^{\mathsf{H}}-\mathbf E_J[n],
	\end{aligned}
\end{equation}
where $\mathbf E_J[n]=\frac1N\sum_{\ell,\ell'}|\ell-\ell'|\mathbf{J}_\ell\mathbf{J}_{\ell'}^{\mathsf{H}} e^{-j2\pi n(\ell-\ell')/N}$ is the edge term, and the first term is the covariance with a CP. For example, for $N_J=1$ and two orthogonal taps of unit norm, $\mathbf R_J[n]$ has the eigenvalues $2-1/N$ and $1/N$, i.e., the jammer occupies two spatial dimensions instead of one.

The projection $\mathbf P^\perp_{\mathbf{J}[n]}$, where $\mathbf P^\perp_{\mathbf M}=\mathbf I-\mathbf M\mathbf M^\dagger$, removes only the first term of \eqref{eq:RJ} and, in the example, leaves the fraction $1/(2N)$ of the jammer power. At a jammer-to-signal ratio (JSR), i.e., a received power ratio of the jammer and one user, of $30$~dB and for $N=64$, this is still $9$~dB above a user.

\subsection{Minimal Filter Order}\label{sec:order}
If the order $p$ is too small, fewer than $B-\rho$ independent annihilators exist, but each additional tap costs a CP sample. The smallest sufficient order follows from a minimal polynomial basis of the left null space of $\mathbf J(\xi)$. The basis has $B-\rho$ rows of minimal degrees $\nu_1\le\dots\le\nu_{B-\rho}$, the left minimal indices of $\mathbf{J}(\xi)$ \cite{Forney1975}. Since $\mathcal{T}_p(\mathbf{J})$ is the transpose of a generalized Sylvester matrix of $\mathbf J(\xi)^{\mathsf T}$, known results apply \cite{Forney1975}, \cite[Th.~3.3, Cor.~3.4]{VanDoorenDopico2018}. First, a row of degree $\nu_i$ generates $\max\{0,p-\nu_i+1\}$ annihilators of order $p$ through its shifts $\xi^m\mathbf g_i^{\mathsf T}(\xi)$. They are independent and exhaust all annihilators,
\begin{equation}\label{eq:dimnull}
	\dim\operatorname{lnull}(\mathcal{T}_p(\mathbf{J}))=\sum_{i=1}^{B-\rho}\max\{0,p-\nu_i+1\}.
\end{equation}
Hence, $B-\rho$ polynomially independent annihilators of order $p$ exist if and only if $p\ge\nu_{B-\rho}$, i.e., the minimal filter order is $p_{\rm min}=\nu_{B-\rho}$. Second, a minimal basis has full row rank $B-\rho$ at every finite $\xi$, so the filter keeps $B-\rho$ spatial dimensions.

The sum $\sum_i\nu_i$ of the indices is at most $N_J(L_J-1)$, the largest possible degree of the column space of $\mathbf J(\xi)$ \cite{Forney1975}. For generic channels, $\rho=N_J$, this sum equals $N_J(L_J-1)$, and the indices differ by at most one \cite[Th.~4.3, Th.~5.1]{VanDoorenDopico2018}, so that
\begin{equation}\label{eq:pgen}
	p_{\rm min}=p_{\rm gen}=\lceil N_J(L_J-1)/(B-N_J)\rceil.
\end{equation}
This is the average of the $B-N_J$ indices, rounded up, as in blind equalization \cite{Slock1994}. This order suffices for all $B-N_J$ filters, which null only the jammer. It is zero for $L_J=1$ (a spatial projection), grows linearly with the jammer memory, and decreases with $B$. Moreover, $\mathcal T_p(\mathbf J)$ has full column rank $N_J(p+L_J)$ for every $p\ge p_{\rm gen}-1$ \cite[Cor.~3.9]{VanDoorenDopico2018}.

\subsection{CP Condition and Frequency-Domain Equivalence}\label{sec:cpc}
After the filter, the users see the channel $\mathbf{G}(\xi)\mathbf{H}(\xi)$ of length $L_u+p$. Their FFT windows contain a circular convolution, free of inter-symbol interference (ISI), if
\begin{equation}\label{eq:cp}
	N_{\rm cp}\ge L_u+p-1.
\end{equation}
With \eqref{eq:pgen}, this means $L_J\le1+(B-N_J)(N_{\rm cp}-L_u+1)/N_J$.

Under \eqref{eq:cp}, the FFT turns the convolutions into matrix products, and the users contribute $\mathbf G[n]\mathbf H[n]\mathbf S[n]$ on subcarrier $n$, where $\mathbf G[n]$ and $\mathbf H[n]$ are the frequency responses of the filter and the user channels. Since the rows of $\mathbf G[n]$ are linearly independent, their Gram matrix $\Gamma[n]=\mathbf G[n]\mathbf G[n]^{\mathsf H}$ is invertible, and $\Psi[n]=\Gamma[n]^{-1/2}\mathbf G[n]$ has orthonormal rows.

The filtered noise $\sum_{m=0}^{p}\mathbf G_m\mathbf w[k-m]$ has the form of the jammer part of \eqref{eq:rx}. With $\mathbf G_m$ for $\mathbf J_\ell$, \eqref{eq:RJ} gives its covariance
\begin{equation}\label{eq:Rw}
	\begin{aligned}
		\mathbf R_{\rm w}[n]&=\sigma^2\big(\Gamma[n]-\mathbf E_G[n]\big),\\
		\mathbf E_G[n]&=\frac1N\sum_{m,m'=0}^{p}|m-m'|\mathbf G_m\mathbf G_{m'}^{\mathsf H}e^{-j\frac{2\pi n(m-m')}{N}}.
	\end{aligned}
\end{equation}
The term $\sigma^2\Gamma[n]$ would result from multiplying white noise by $\mathbf G[n]$, and $\mathbf E_G[n]$ is the edge term of the filter, since the noise has no CP. The noise stays uncorrelated across OFDM symbols, since the FFT windows are $N_{\rm cp}\ge p$ samples apart.

To see how this filter acts on the users, let $\mathbf G(\xi)$ be a minimal basis, $\rho=N_J$, and let $\mathbf J[n]$ have rank $N_J$. The $B-N_J$ orthonormal rows of $\Psi[n]$ lie in $\operatorname{lnull}(\mathbf J[n])$, which has the same dimension, so $\Psi[n]^{\mathsf H}\Psi[n]=\mathbf P^\perp_{\mathbf J[n]}$. The normalized filter thus acts on the users like a projection on each subcarrier, whereas its noise has the covariance $\sigma^2(\mathbf I-\boldsymbol\Delta[n])$ with $\boldsymbol\Delta[n]=\Gamma[n]^{-1/2}\mathbf E_G[n]\Gamma[n]^{-1/2}$.

The exact filter thus removes the jammer and costs the users the same $N_J$ spatial dimensions as without edge effects. A time-domain projection without memory would remove up to $N_JL_J$ dimensions \cite[Sec.~V]{MartiStuder2023}, whereas the filter consumes CP samples. However, its noise is colored, and the deviation $\boldsymbol\Delta[n]$ grows with $p/N$ and for nearly dependent rows of $\mathbf G[n]$, common in long filters, but not with the jammer power.

\section{Blind C-MASH Receiver}\label{sec:rx}
We now combine the results into a receiver that estimates the filter from a single noisy frame, see Fig.~\ref{fig:principle}(c). It only knows $\mathbf C$, the pilots, $\sigma^2$, and $L_u$, but neither $\mathbf J(\xi)$, $L_J$, $N_J$, the jammer waveform and activity, nor the filter order.

\subsection{Estimation of the Filter}\label{sec:filt}
With noise, the left null space of $\mathcal H_p$ in \eqref{eq:hankel} no longer consists of the annihilators, but they can still be recognized as the directions that contain noise but no jammer. To find them, we compute the sample covariance of the $K_p$ observations,
\begin{equation}\label{eq:Rhat}
	\widehat{\mathbf R}_p=\frac{1}{K_p}\mathcal H_p\mathcal H_p^{\mathsf H}=\frac{1}{K_p}\mathcal Z_p\big(\mathbf I-\boldsymbol\Phi_p^\dagger\boldsymbol\Phi_p\big)\mathcal Z_p^{\mathsf H}.
\end{equation}
The second form, with the pseudoinverse $(\cdot)^\dagger$, holds since $\mathcal H_p=\mathcal Z_p\mathbf V_p$ and $\mathbf V_p\mathbf V_p^{\mathsf H}=\mathbf I-\boldsymbol\Phi_p^\dagger\boldsymbol\Phi_p$, so $\mathbf V_p$ is not needed. Averaged over the noise, the covariance is
\begin{equation}\label{eq:Rmean}
	\mathbb E\{\widehat{\mathbf R}_p\}\approx\frac{1}{K_p}\mathcal T_p(\mathbf J)\mathbf A_p\mathbf A_p^{\mathsf H}\mathcal T_p(\mathbf J)^{\mathsf H}+\sigma^2\mathbf I.
\end{equation}
The jammer term vanishes for the annihilators and, if they are identifiable by \eqref{eq:identcond}, for no other direction. The annihilators are then exactly the conjugate transposes of the eigenvectors of \eqref{eq:Rmean} with the smallest eigenvalue $\sigma^2$.

In a finite frame, the noise eigenvalues of $\widehat{\mathbf R}_p$ spread around $\sigma^2$, and a threshold must separate them from those of the jammer, similar to the user and interference eigenvalues in \cite{Teeti2015}. For white columns and large dimensions, they stay below the Marchenko--Pastur edge $\sigma^2(1+\sqrt{B(p+1)/K_p})^2$. Since the windows overlap, we multiply this edge by $\vartheta=1.1$ (Line~4 of Algorithm~\ref{alg:mb}), which simulated noise rarely exceeds.

Since $p$ is also unknown, Algorithm~\ref{alg:mb} increases $p$ from zero and collects the rows of the filter, conjugate-transposed to columns, in the set $\mathcal G$. At each order, the eigenvectors below the threshold contain the shifts $\mathcal S_p$ of the annihilators found at lower orders and new ones, and only the latter are added to $\mathcal G$ (Lines~5--8). As in the order-recursive approach of \cite{ZunigaHenrion2009}, this reproduces the structure \eqref{eq:dimnull} of a minimal basis. The result is a filter $\widehat{\mathbf G}(\xi)$ with $\hat R=|\mathcal G|$ rows and order $\hat p$.

If $\rho$ is unknown, the search stops once the number of rows no longer grows, which is exact for generic channels, since their minimal indices differ by at most one. In any case, the order is limited to $p_{\max}=\min\{N_{\rm cp}-L_u+1,\Delta-L_u\}$, as required by \eqref{eq:cp} and Lemma~\ref{lem:pilot}.

\begin{algorithm}[!t]
	\caption{Blind Minimal-Basis Estimation}\label{alg:mb}
	\begin{algorithmic}[1]
		\footnotesize
		\Require projected samples $\mathbf z_i[q]$, pilots, $\sigma^2$, $\vartheta$, $p_{\max}$, and $\rho$ if it is known
		\State $\mathcal G\leftarrow\emptyset$; $\bar R\leftarrow B-\rho$ if $\rho$ is known, else $\bar R\leftarrow B$
		\For{$p=0,1,\dots,p_{\max}$}
		\State form $\mathcal Z_p$ and $\boldsymbol\Phi_p$, and compute $\widehat{\mathbf{R}}_p$ by \eqref{eq:Rhat}
		\State $\mathbf E_p\leftarrow$ eigenvectors of $\widehat{\mathbf{R}}_p$ whose eigenvalues do not exceed $\vartheta\sigma^2(1+\sqrt{B(p+1)/K_p})^2$
		\State $\mathcal S_p\leftarrow$ all shifts of the vectors in $\mathcal G$, embedded in $\mathbb{C}^{B(p+1)}$
		\State $n_{\rm add}\leftarrow\min\{\max\{0,\dim\mathbf E_p-\dim\mathcal S_p\},\bar R-|\mathcal G|\}$
		\If{$n_{\rm add}>0$}
		\State add to $\mathcal G$, with degree $p$, the $n_{\rm add}$ directions $\mathbf v$ of least energy $\mathbf v^{\mathsf H}\widehat{\mathbf R}_p\mathbf v$ in the span of the left singular vectors of $\mathbf P^\perp_{\mathcal S_p}\mathbf E_p$ whose singular values exceed $1/2$
		\EndIf
		\State stop if $|\mathcal G|\ge\bar R$, or if $\rho$ is unknown, $p\ge1$, $|\mathcal G|>0$, and $n_{\rm add}=0$
		\EndFor
		\State \Return $\hat p$ (largest degree in $\mathcal G$) and $\widehat{\mathbf{G}}(\xi)$ from the rows $\mathbf v^{\mathsf H}$, $\mathbf v\in\mathcal G$
	\end{algorithmic}
\end{algorithm}

\subsection{Estimation of the Filtered Channel}\label{sec:chest}
Applying the estimated filter as in \eqref{eq:yf}, removing the CP, and taking the FFT gives the signal $\mathbf Y_{\rm f}[n]\in\mathbb C^{\hat R\times L}$, which contains the users with the channel $\mathbf F[n]=\widehat{\mathbf G}[n]\mathbf H[n]\in\mathbb C^{\hat R\times U}$ (Section~\ref{sec:cpc}). The projection onto the pilot dimensions gives
\begin{equation}\label{eq:Yp}
	\mathbf Y_{\rm f}[n]\mathbf C_{\rm p}^{\mathsf H}=\mathbf F[n]\mathbf P[n]+\mathbf E[n],
\end{equation}
where $\mathbf E[n]\in\mathbb C^{\hat R\times r}$ contains the filtered noise and the jamming that remains because the filter is only an estimate.

The filter and the user channel together have $T=L_u+\hat p$ taps. Let $\mathbf f_{u,t}\in\mathbb C^{\hat R}$, $t=0,\dots,T-1$, be those of user $u$, so column $u$ of $\mathbf F[n]$ is $\sum_t\mathbf f_{u,t}e^{-j2\pi nt/N}$. With $p_{u,i}[n]$ from \eqref{eq:pilots}, column $i$ of \eqref{eq:Yp}, $\mathbf y_i[n]$, contains tap $\mathbf f_{u,t}$ with the factor $a_i[n]e^{-j2\pi n(t+(u-1)\Delta)/N}$. Since $T\le\Delta$, all delays $t+(u-1)\Delta$ differ, and the exponentials are orthogonal over the $N$ subcarriers. The least-squares estimate is thus a correlation, averaged over the $r$ pilot dimensions,
\begin{equation}\label{eq:fhat}
	\widehat{\mathbf f}_{u,t}=\frac{1}{rN}\sum_{i=1}^{r}\sum_{n=0}^{N-1}a_i^*[n]\mathbf y_i[n]e^{j2\pi n(t+(u-1)\Delta)/N}.
\end{equation}
If the entries of $\mathbf E[n]$ are white with variance $\sigma_{\rm e}^2$, the resulting $\widehat{\mathbf F}[n]$ has the error variance $T\sigma_{\rm e}^2/(rN)$ per entry.

\subsection{Residual Interference and Data Detection}\label{sec:resid}
The detector also needs the covariance of the disturbance $\mathbf E[n]$, which has two parts. The covariance $\widehat{\mathbf R}_{\rm w}[n]$ of the filtered noise is known from \eqref{eq:Rw} with the estimated taps $\widehat{\mathbf G}_m$. The remaining jamming is unknown, but the pilot dimensions reveal it. Subtracting the users from \eqref{eq:Yp} leaves the residual
\begin{equation}\label{eq:Ehat}
	\widehat{\mathbf E}[n]=\mathbf Y_{\rm f}[n]\mathbf C_{\rm p}^{\mathsf H}-\widehat{\mathbf F}[n]\mathbf P[n].
\end{equation}
One subcarrier provides only $r$ residual vectors, so we average over the $2W+1$ subcarriers around $n$. The covariance estimate is the sum of both parts,
\begin{equation}\label{eq:Qhat}
	\widehat{\mathbf Q}[n]=\widehat{\mathbf R}_{\rm w}[n]+\frac{1}{(2W+1)r_{\rm e}}\sum_{n'=n-W}^{n+W}\widehat{\mathbf E}[n']\widehat{\mathbf E}[n']^{\mathsf H},
\end{equation}
where $n'$ is taken modulo $N$. We use $r_{\rm e}=r-UT/N$ instead of $r$, since the fit of $UT$ taps to $N$ subcarriers absorbs a part of the disturbance. The noise enters $\widehat{\mathbf Q}[n]$ twice, but for few residual vectors, the sum alone could be singular.

Finally, $\mathbf D[n]^{\mathsf H}\mathbf Y_{\rm f}[n]\mathbf C_{\rm d}^{\mathsf H}$ estimates the data symbols with the linear minimum mean-square error (LMMSE) detector
\begin{equation}\label{eq:det}
	\mathbf D[n]=\big(\widehat{\mathbf F}[n]\widehat{\mathbf F}[n]^{\mathsf H}+\widehat{\mathbf Q}[n]\big)^{-1}\widehat{\mathbf F}[n].
\end{equation}
With the true covariance $\mathbf Q[n]$ of the disturbance and the columns $\mathbf d_u[n]$ of $\mathbf D[n]$ and $\mathbf f_u[n]$ of $\mathbf F[n]$, the signal-to-interference-plus-noise ratio (SINR) of user $u$ is
\begin{equation}\label{eq:sinr}
	\mathrm{SINR}_{u,n}=\frac{|\mathbf d_u[n]^{\mathsf H}\mathbf f_u[n]|^2}{\sum\limits_{u'\ne u}|\mathbf d_u[n]^{\mathsf H}\mathbf f_{u'}[n]|^2+\mathbf d_u[n]^{\mathsf H}\mathbf Q[n]\mathbf d_u[n]}.
\end{equation}
With Gaussian codewords and interference treated as Gaussian noise, the achievable SE is
\begin{equation}\label{eq:se}
	\mathrm{SE}=\Big(1-\frac{r}{L}\Big)\Big(\frac{N}{N+N_{\rm cp}}\Big)\sum_{u=1}^{U}\mathbb E\{\log_2(1+\mathrm{SINR}_{u,n})\},
\end{equation}
where the expectation includes the average over the subcarriers. Filter estimation takes $O(B^2rM_q(\hat p+1)^3+B^3(\hat p+1)^4)$ operations per frame, and filtering $O(\hat RB(\hat p+1))$ per sample.

\section{Numerical Results}\label{sec:num}
\textbf{\emph{Default setup:}} Unless stated otherwise, the BS has $B=16$ antennas and serves $U=4$ users, the jammer has $N_J=2$ antennas, and a frame has $L=28$ OFDM symbols. The OFDM numerology follows Wi-Fi (IEEE 802.11a) at $20$~MHz, i.e., $N=64$ subcarriers spaced by $312.5$~kHz and a CP of $N_{\rm cp}=16$ samples ($0.8~\mu$s), so a frame lasts $T_{\rm frame}=112~\mu$s. Even at a user speed of $60$~km/h and a carrier frequency of $5$~GHz, the maximum Doppler shift is $f_{\rm D}\approx278$~Hz, and the coherence time $0.423/f_{\rm D}\approx1.5$~ms is more than $13$ times as long. Since $f_{\rm D}T_{\rm frame}\approx0.03\ll1$, the user channels count as static, and the strong jammer is assumed to be slower. The signal-to-noise ratio (SNR) is $0$~dB per user and BS antenna. With Rayleigh fading, the user channels have $L_u=4$ equal-power taps at the sampling rate of $20$~MHz, i.e., delays of up to $150$~ns, well within the CP. Their $50\%$ coherence bandwidth of $3.1$~MHz spans about $10$ subcarriers, so they are flat per subcarrier but frequency selective over the band. The $L_J=12$ jammer taps follow an exponential power delay profile with a mean excess delay of one sample, truncated at $-35$~dB. The jammer sends \emph{barrage}, i.e., i.i.d.\ Gaussian samples without a pause at a total JSR of $30$~dB.

\textbf{\emph{Fair comparison:}} Each receiver uses its own frame, but all of them spend $r=8$ of the $L$ dimensions on training, whether these carry pilots or stay empty, and each user has the pilot energy $r$ and the data energy $L-r$ per subcarrier, normalized to the symbol power (${\rm SNR}=1/\sigma^2$). The free parameters of all receivers, including C-MASH, are selected at every point by the average SE over $100$ frames. The results are averages over $500$ other frames, which are the same for all receivers.

\textbf{\emph{Performance measures:}} We use the SE \eqref{eq:se}, which accounts for the training and the CP. We also show the effective SINR $2^{\bar\eta}-1$, where $\bar\eta$ is the average of $\log_2(1+\mathrm{SINR}_{u,n})$. It excludes this overhead and shows the jammer suppression.

\textbf{\emph{Receivers and baselines:}} \emph{C-MASH} uses all $r$ training dimensions for pilots, and only $W$ in \eqref{eq:Qhat} is selected. \emph{C-MASH (known $\mathbf J$)} computes the filter from the exact jammer channel and shows the cost of blind estimation. \emph{MASH} \cite{MartiStuder2025TSP} works on each subcarrier with orthogonal pilots in $U$ dimensions and $r-U\ge1$ empty ones, whose energy goes to the pilots. In its favor, we average the jammer covariance over $2W+1$ subcarriers, which \cite{MartiStuder2025TSP} does not, and select $W$ and the better variant, MASH-L or MASH-M (with QPSK symbols). The \emph{space-time equalizer (STE)} \cite{TangHeath2005} with the independent norm constraint (INC) has one filter over antennas and delays per user, which suppresses the jammer and the other users and shortens the channel to at most $\min\{N_{\rm cp}+1,\Delta\}$ taps. It is trained with the pilots of C-MASH, sent openly in the first $r$ OFDM symbols, and its order is selected from $0$ to $12$. Three references use the frame of C-MASH. \emph{Genie LMMSE} detection knows the exact jammer covariance, e.g., \eqref{eq:RJ}, and shows how far linear detection on each subcarrier can go. With \emph{no mitigation}, the detector ignores the jammer, and \emph{jammer-free} is the system without it.

\begin{figure}[!t]
	\centering
	\includegraphics[width=0.75\columnwidth]{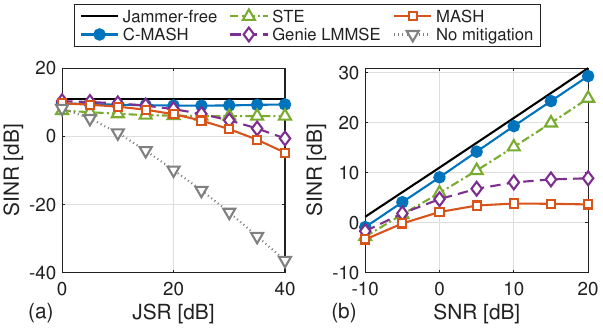}
	\caption{SINR versus (a) JSR and (b) SNR. The legend applies to both panels.}
	\label{fig:suppression}
\end{figure}

\textbf{\emph{Suppression of the jammer:}} Fig.~\ref{fig:suppression}(a) shows the SINR as the jammer becomes stronger. Genie LMMSE performs best up to a JSR of $10$~dB but then falls behind because, like MASH, it acts after the FFT and cannot escape the edge term in \eqref{eq:RJ}, which grows with the jammer power. In contrast, the SINR of C-MASH stays within 2~dB of the jammer-free system at every JSR and exceeds that of genie LMMSE by 10~dB at a JSR of $40$~dB. The STE also withstands strong jammers, but its SINR is 2.1 to 3.4~dB lower, mainly because one short filter per user combines the antennas for all subcarriers.

Fig.~\ref{fig:suppression}(b) shows the SINR versus the SNR. While residual jamming limits the receivers that work on each subcarrier, C-MASH does not saturate and is only 1.6~dB worse than the jammer-free system at an SNR of $20$~dB.

\begin{figure}[!t]
	\centering
	\includegraphics[width=0.75\columnwidth]{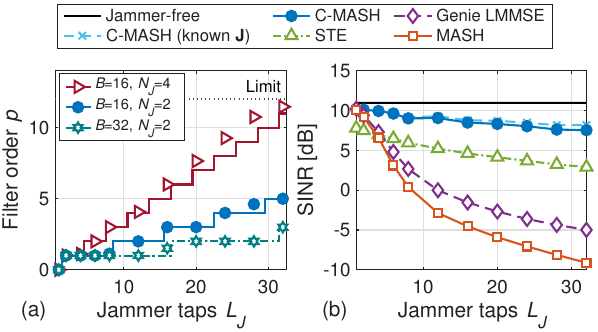}
	\caption{Barrage over $L_J$ equal-power taps. (a) Order $p_{\rm gen}$ (lines) and average order found by Algorithm~\ref{alg:mb} (markers). (b) SINR for $(B,N_J)=(16,2)$.}
	\label{fig:length}
\end{figure}

\textbf{\emph{Length of the channels:}} Fig.~\ref{fig:length}(a) shows how the filter order grows with $L_J$. The order found by Algorithm~\ref{alg:mb} exceeds the generic order \eqref{eq:pgen} by less than two taps on average, although $N_J$ and $L_J$ are unknown. Even for a channel twice as long as the CP ($L_J=32$), the average stays below $p_{\max}=12$.

Fig.~\ref{fig:length}(b) shows the SINR. Without an edge effect ($L_J=1$), all receivers but the STE perform alike. For $L_J>12$, the receivers on each subcarrier fall below $0$~dB, whereas C-MASH degrades slowly. With known $\mathbf J$, its gap to the jammer-free system grows from 0.8 to 2.8~dB, mainly because long filters color the noise. Blind estimation costs at most 0.6~dB more, while the gain over the STE grows from 2.4 to 4.6~dB.

Table~\ref{tab:lu} shows that C-MASH also copes well with longer user channels. From one to $14$ taps, it loses only 7\% of its SE, whereas the STE loses more than half, since its filters cannot follow a user channel that changes over the band.

\begin{table}[!t]
	\centering
	\caption{SE [bit/s/Hz] for Different Numbers $L_u$ of User Taps}\label{tab:lu}
	\footnotesize
	\begin{tabular}{@{}lcccccc@{}}
		\toprule
		$L_u$&$1$&$2$&$4$&$8$&$12$&$14$\\
		\midrule
		C-MASH&\textbf{7.38}&\textbf{7.31}&\textbf{7.25}&\textbf{7.12}&\textbf{7.02}&\textbf{6.84}\\
		STE&6.56&5.85&5.23&4.40&3.54&3.04\\
		Genie LMMSE&4.66&4.58&4.51&4.37&4.24&4.19\\
		MASH&3.33&3.27&3.17&2.95&2.82&2.77\\
		\bottomrule
	\end{tabular}
\end{table}

\begin{figure}[!t]
	\centering
	\includegraphics[width=0.75\columnwidth]{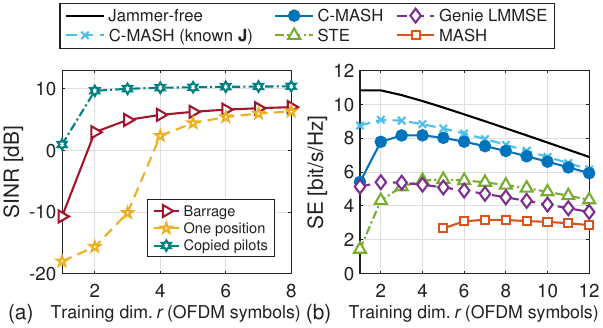}
	\caption{(a) SINR of C-MASH for barrage and one position ($N_J=4$) and copied pilots ($N_J=1$). (b) SE for barrage ($N_J=2$). $U=4$ in both panels.}
	\label{fig:pilots}
\end{figure}

\textbf{\emph{Training overhead:}} Fig.~\ref{fig:pilots}(a) shows the SINR of C-MASH for three jammers and confirms the rule $r\ge\max\{N_J,2\}$. Barrage from four antennas is revealed by only two pilot dimensions, since each observes it at many positions. The second jammer also has four antennas but is active only at position $q=40$ of every symbol. As Theorem~\ref{thm:ident} predicts, C-MASH fails for $r<4$, and the SINR rises by 12.5~dB from $r=3$ to $r=4$. The third one copies the known pilots with one antenna over $L_J=4$ equal-power taps. With $r=1$, it hides behind the users (Proposition~\ref{prop:copy}), but a second dimension exposes it and raises the SINR from 1.0 to 9.7~dB.

Fig.~\ref{fig:pilots}(b) shows the SE versus the training overhead. Each dimension takes the fraction $1/L$ of the frame but also provides new observations, so the SE has a maximum. C-MASH reaches it with only three or four dimensions, and its SE of 8.2~bit/s/Hz is 47\% higher than the maximum of the STE, the best baseline. If $N_J$ is uncertain, one dimension too many is much better than one too few. MASH needs at least $U+1=5$ dimensions and is nearly optimal with eight. We thus use $r=8$, which also satisfies $r\ge N_J$ for up to eight jammer antennas but costs C-MASH 11\% of its maximum.

\begin{figure}[!t]
	\centering
	\includegraphics[width=0.75\columnwidth]{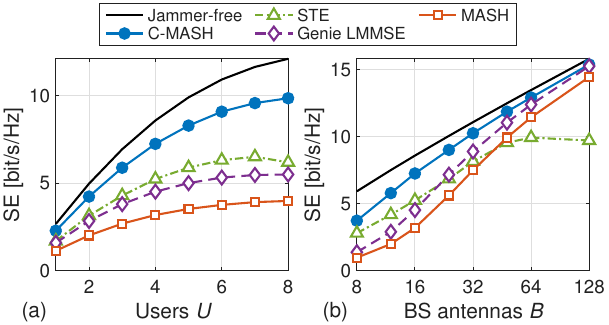}
	\caption{SE for barrage ($N_J=2$) versus the number of (a) users with $r=U+4$ and $B=16$ and (b) BS antennas with $U=4$ (same legend).}
	\label{fig:scaling}
\end{figure}

\textbf{\emph{Users and antennas:}} Fig.~\ref{fig:scaling}(a) shows the SE versus the number of users. The training grows with them, $r=U+4$, so that MASH always has four empty dimensions. C-MASH outperforms the STE by 35\% for one user and by 59\% for eight, where the STE even loses SE with the last user.

Fig.~\ref{fig:scaling}(b) shows that C-MASH achieves with only $16$ antennas the SE for which genie LMMSE needs about 24, the STE about 26, and MASH about 31. A large array can also null the edge term, so genie LMMSE and MASH come within 1\% and 6\% of C-MASH with $128$ antennas. In contrast, the STE saturates, since more coefficients rely on the same training.

\begin{figure}[!t]
	\centering
	\includegraphics[width=0.75\columnwidth]{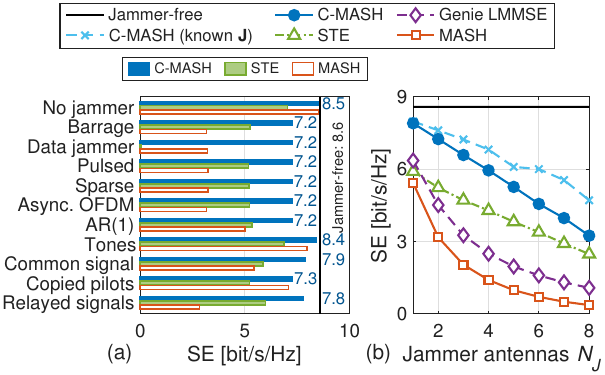}
	\caption{SE for (a) ten jammer waveforms and (b) barrage from $N_J$ antennas.}
	\label{fig:jammers}
\end{figure}

\textbf{\emph{Jammer waveforms and jammer antennas:}} Fig.~\ref{fig:jammers}(a) shows the SE for ten waveforms of equal average power. The \emph{data jammer} sends barrage but is silent in the first $r$ OFDM symbols. The \emph{pulsed} jammer alternates $29$ Gaussian samples with a pause of $68$, and the \emph{sparse} one hits each sample with probability $0.1$. \emph{Asynchronous OFDM} has $48$ subcarriers, a CP of $5$ samples, and random timing. \emph{AR(1)} is a narrowband Gaussian process with correlation $0.95$ between adjacent samples. For \emph{tones}, each antenna sends a sinusoid of random phase and frequency. For the \emph{common signal}, all antennas send the same Gaussian samples. For \emph{copied pilots}, the jammer randomly combines all pilots in every symbol. For \emph{relayed signals}, each antenna repeats the signal of one user without error, as in \cite{MartiStuder2025TSP}, with a random delay of $1$ to $80$ samples per frame.

For the six waveforms from barrage to AR(1), C-MASH achieves the same SE of 7.2~bit/s/Hz, since its filter annihilates the jammer channel and not a particular waveform. The STE fails for the data jammer, which skips its open training. MASH comes close to C-MASH only without an edge effect, i.e., if there is no jammer, for tones, which the channel only scales, and for copied pilots, which are CP-compliant. Tones and the common signal excite only a part of the jammer channel, so C-MASH removes less and its SE is higher.

Relayed signals contain $\mathbf C$, so Theorem~\ref{thm:ident} and Propositions~\ref{prop:copy} and \ref{prop:sameframe} do not cover them, but on average, C-MASH achieves a higher SE than for barrage. After a short delay, they act like an extra user path, whereas after a longer one, they no longer cancel with the pilots, so the filter removes them.

Fig.~\ref{fig:jammers}(b) shows the SE for a jammer that splits its power over up to eight antennas. Each antenna costs the users one spatial dimension and raises the generic order up to $p_{\rm gen}=11$, close to $p_{\max}=12$. C-MASH loses SE but still outperforms all baselines, with a gain over the STE shrinking from 2.0 to 0.8~bit/s/Hz. MASH and genie LMMSE lose SE faster, since every antenna also adds an edge term. The ratio $B/N_J$ is decisive: C-MASH reaches 38\% and 84\% of the jammer-free SE for $B/N_J=2$ and $8$, and 97\% for $64$ (Fig.~\ref{fig:scaling}(b)).

\section{Conclusion}\label{sec:concl}

This paper developed C-MASH, a blind space-time receiver that replaces per-subcarrier jammer suppression with a short convolutional nulling filter. All users share a few secret pilot dimensions, so no empty dimensions are needed, and the pilots serve both filter identification and channel estimation. The analysis gives the pilot requirements and the minimum filter order and shows that the CP need cover only the user channels and the filter. In simulations with strong CP-violating jamming, C-MASH outperforms the considered baselines and approaches jammer-free performance if the BS has sufficiently more antennas than the jammer. Future work will investigate data-aided estimation for larger jammers and tracking of time-varying jammer channels.

\appendix[Proofs of Lemma~\ref{lem:pilot} and Propositions~\ref{prop:copy} and \ref{prop:sameframe}]

\begin{IEEEproof}[Proof of Lemma~\ref{lem:pilot}]
	By \eqref{eq:phi}, the entries of $\bar{\boldsymbol\varphi}_i[q]$ are $\varphi_i[q-d]$ with the $D$ delays $d=t+(u-1)\Delta$, $t=0,\dots,L_u+p-1$, $u=1,\dots,U$. Hence, $\bar{\boldsymbol\varphi}_i[q]=\mathbf E\operatorname{diag}(a_i[0],\dots,a_i[N-1])\mathbf f[q]$, where row $d$ of $\mathbf E\in\mathbb C^{D\times N}$ has the entries $e^{-j2\pi nd/N}$, and $\mathbf f[q]\in\mathbb C^N$ has the entries $W_{n,q}$. With $L_u+p\le\Delta$, all delays differ and are below $N$.

	(a) The rows of $\mathbf E$ are different rows of the Fourier matrix, so $\operatorname{rank}\mathbf E=D$. The diagonal matrix is invertible. Since $M_q\ge N$, $\mathcal Q_p$ contains $N$ consecutive positions, whose vectors $\mathbf f[q]$ form a unitary matrix. The product thus has rank $D$.

	(b) Consider one of the finitely many choices of $D$ windows. Their determinant is a polynomial in the symbols $a_i[n]$, i.e., a finite Fourier series in their phases. It vanishes only on a set of measure zero if it is nonzero for one example, whose symbols need not be of unit modulus. Let $D_i$ of the windows belong to dimension $i$. Divide $D$ consecutive subcarriers into $r$ groups of $D_1,\dots,D_r$ consecutive ones, and let $a_i[n]=1$ on group $i$ and $a_i[n]=0$ elsewhere. The matrix of the windows is then the product of the $D$ columns of $\mathbf E$ on these subcarriers and a block-diagonal matrix whose block $i$ contains the $D_i$ vectors $\mathbf f[q]$ on group $i$. The first matrix and all blocks consist of consecutive powers of different numbers, so they are scaled Vandermonde matrices and invertible.
\end{IEEEproof}

\begin{IEEEproof}[Proof of Proposition~\ref{prop:copy}]
	(a) The projection gives $\mathbf U[q]\mathbf c_1^*=\sum_u\tilde{\mathbf b}_u\varphi_1[q-(u-1)\Delta]$ with $\tilde{\mathbf b}_u=\sum_s[\mathbf C_{\rm p}]_{1,s}^*\mathbf b_{s,u}$, so the left-hand side of \eqref{eq:escape} is $\sum_{t,u}\mathbf a_t^{\mathsf T}\tilde{\mathbf b}_u\varphi_1[q-t-(u-1)\Delta]$. Since $L_J\le L_u$, all lags $t\le P-1\le L_u+p-1$ stay within the symbol ($q-t\ge0$), and every sample in this sum is an entry of $\bar{\boldsymbol\varphi}_1[q]$. Its weights $\mathbf a_t^{\mathsf T}\tilde{\mathbf b}_u$ thus form a solution $\mathbf m$ of \eqref{eq:escape} for every $\mathbf a$.

	(b) Suppose that the signal is invisible. Let $\mathbf v_q^{\mathsf T}$ be the row of $\mathbf U[q]$ of an antenna that is active at some $q_0\in\mathcal Q_p$, i.e., $\mathbf v_{q_0}\ne\mathbf 0$, and let $\mathbf a$ select this antenna at lag $0$. Then, \eqref{eq:escape} reads $\mathbf v_q^{\mathsf T}\mathbf c_i^*=\mathbf m^{\mathsf T}\bar{\boldsymbol\varphi}_i[q]$ for all $i$ and all $q\in\mathcal Q_p$. By Lemma~\ref{lem:pilot}(a), the equations for $i=1$ alone determine $\mathbf m$, so $\mathbf m$ does not depend on $\mathbf c_2$. For $i=2$ and $q=q_0$, $\mathbf v_{q_0}^{\mathsf T}\mathbf c_2^*$ must thus equal a number that does not depend on $\mathbf c_2$. However, $\mathbf v_{q_0}^{\mathsf T}\mathbf c_2^*$ is nonzero with probability one, and its phase is uniformly distributed for given $\mathbf c_1$, since $\mathbf C$ keeps its distribution if only $\mathbf c_2$ is multiplied by a phase factor. Equality therefore has probability zero.
\end{IEEEproof}

\begin{IEEEproof}[Proof of Proposition~\ref{prop:sameframe}]
	Let $\underline{\mathbf g}^{\mathsf T}$ be a row of $\underline{\mathbf G}$ and $\mathbf a^{\mathsf T}=\underline{\mathbf g}^{\mathsf T}\mathcal T_p(\mathbf J)$. The jammer at its output is $\mathbf v_q^{\mathsf T}=\sum_t\mathbf a_t^{\mathsf T}\mathbf U[q-t]\in\mathcal X$. Since $\underline{\mathbf g}^{\mathsf T}\mathcal H_p=\mathbf a^{\mathsf T}\mathbf A_p=\mathbf 0$, \eqref{eq:escape} gives $\mathbf v_q^{\mathsf T}\mathbf c_i^*=\mathbf m^{\mathsf T}\bar{\boldsymbol\varphi}_i[q]$ for all $i$ and all $q\in\mathcal Q_p$.

	We first show that $\mathbf m=\mathbf 0$. There are weights $\beta_1,\dots,\beta_r$, not all zero, with $\sum_i\beta_i\mathbf v^{\mathsf T}\mathbf c_i^*=0$ for all $\mathbf v^{\mathsf T}\in\mathcal X$, since these are only $\delta<r$ linear equations, one per basis vector of $\mathcal X$. This yields $\mathbf m^{\mathsf T}\sum_i\beta_i\bar{\boldsymbol\varphi}_i[q]=0$ for all $q\in\mathcal Q_p$. The vectors $\sum_i\beta_i\bar{\boldsymbol\varphi}_i[q]$ are the pilot windows for the symbols $\sum_i\beta_ia_i[n]$, which are nonzero on all subcarriers with probability one, since the weights do not depend on the pilots. By Lemma~\ref{lem:pilot}(a), these windows span $\mathbb C^D$, so $\mathbf m=\mathbf 0$.

	It follows that $\mathbf v_q^{\mathsf T}\mathbf C_{\rm p}^{\mathsf H}=\mathbf 0$. Since $\dim\mathcal X<r$, the projection preserves this dimension with probability one (Section~\ref{sec:obs}) and maps no nonzero element of $\mathcal X$ to zero. Hence, $\mathbf v_q=\mathbf 0$ for all $q\in\mathcal Q_p$, including the FFT window by \eqref{eq:cp}.
\end{IEEEproof}

\bibliographystyle{IEEEtran}
\bibliography{c_mash_refs}

\end{document}